\documentclass[letterpaper]{article}
\usepackage{aaai2027}
\usepackage[hyphens]{url}
\usepackage{graphicx}
\usepackage[numbers]{natbib}
\usepackage{caption}
\usepackage{booktabs}
\usepackage{amsmath,amssymb}
\newcommand{\projectname}{LyCodec}
\title{\projectname: Scaling Neural Audio Codecs for High-Bitrate Music Streaming with Coordinated Band Modeling}
\author{Lixing He\thanks{This work was done during an internship at Tencent Music Entertainment.}\textsuperscript{1,2}, Zhouxuan Chen\textsuperscript{2}, Mingshuai Liu\textsuperscript{2}, Wucheng Wang\textsuperscript{2}, Qiaoyu Yang\textsuperscript{3}, Lingcheng Kong\textsuperscript{2}, Bin Wu\textsuperscript{2}, Wenjiang Zhou\textsuperscript{2}}
\affiliations{
    \textsuperscript{1}The Chinese University of Hong Kong\\
    \textsuperscript{2}Tencent Music Entertainment\\
    \textsuperscript{3}Georgia Institute of Technology\\
    1155170464@link.edu.cuhk.edu
}

\begin{document}

\maketitle

\begin{abstract}
    Neural audio codecs perform well at low bitrates, but scaling them to high-bitrate music remains underexplored: additional RVQ stages may exhibit poor utilization and provide diminishing reconstruction gains, while larger decoders increase computation. We present \projectname, a spectrogram-domain codec for 124 kbps mono audio. It decomposes the complex STFT into a low-band branch and a full-band residual branch, then conditions residual decoding on the quantized low-band representation after RVQ. On music, \projectname~achieves a Mel-spectrogram distance of 0.01296, MAE of 0.00333, and SNR of 26.67 dB with 650M convolutional-decoder MACs/s. At the same bitrate, it improves all reported reconstruction metrics over a reduced-width DAC baseline under this accounting convention. In separate end-to-end engineering tests, the decoder sustained background playback on mobile devices from multiple major vendors; these tests demonstrate feasibility on the tested device-runtime configurations rather than provide a standardized latency comparison.
\end{abstract}

\section{Introduction}

\label{sec:intro}

Recent neural audio codecs (NACs), including SoundStream, EnCodec, and DAC, have made low-bitrate reconstruction practical and provide widely used token representations for audio generation and language modeling~\cite{zeghidour2021soundstream,defossez2022high,kumar2023high}. Their behavior in the high-bitrate regime, however, has received less attention. Music streaming makes this regime particularly demanding: additional bits must improve the reconstruction of dense mixtures, sustained harmonics, sharp transients, and spectrally distributed detail without requiring an impractically large decoder. Simply activating more residual vector quantization (RVQ) stages can produce diminishing refinement when late codebooks are poorly utilized, whereas widening latents or using heavier decoders increases architectural cost. The central scaling question is therefore not merely how to increase the transmitted bitrate, but how to convert those additional bits into consistent reconstruction gains under a constrained decoding budget.

\begin{figure}[t]
    \centering
    \includegraphics[width=\columnwidth]{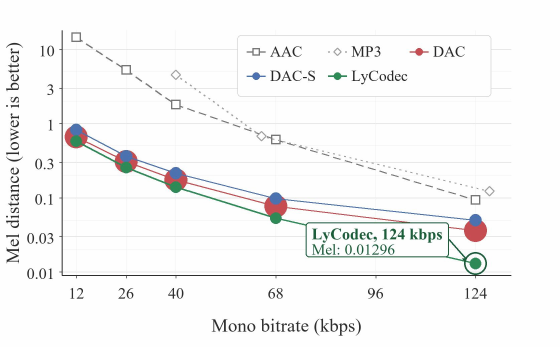}
    \caption{Mel-spectrogram distance versus mono bitrate on the music test set. Marker size encodes convolutional-decoder MACs/s for the neural systems (\projectname: 0.65G; DAC-S: 1.7G; DAC: 230G) under the accounting convention defined in the experiments; these values are architecture-level diagnostics, not total system cost or end-to-end latency.}
    \label{fig:pareto}
\end{figure}

We argue that this difficulty partly reflects a mismatch between the inductive bias of common NACs and the structure of high-quality audio coding. Many mature perceptual codecs expose frequency structure explicitly, allocating bits according to spectral content and applying complementary coding tools across frequency regions. Opus, for example, combines low- and high-frequency mechanisms in a hybrid transform-domain design~\cite{valin2016high}. Such structure is useful for music because fundamental and lower-harmonic energy often concentrate at lower frequencies, while transients, upper harmonics, and texture span the mid and high frequencies. A single full-band neural bottleneck must learn both this spectral organization and its rate allocation implicitly.

These observations expose four barriers to scaling NACs toward high-bitrate music streaming. First, waveform-domain models must learn time--frequency locality implicitly. Second, a single full-band latent stream does not explicitly represent frequency-dependent bit allocation. Third, independently coded frequency branches cannot adapt their decoded representations to the quantized information transmitted by other branches. Fourth, a common route to higher bitrate---activating deeper RVQ stacks---makes training more vulnerable to codebook collapse, poor utilization, and weak late-stage refinement. Addressing the high-bitrate regime therefore requires both an architecture that uses spectral structure and a quantization strategy that enables additional codebooks to contribute measurable reconstruction improvements.

This paper revisits high-bitrate NAC design around these constraints. We propose \projectname, a hybrid spectrogram-domain neural audio codec for music streaming. Instead of encoding the waveform with one full-band latent stream, \projectname~maps audio into a complex STFT representation and decomposes coding into a low-band branch and a full-band residual branch. The low-band branch codes the selected lower-frequency region; the residual branch codes the remaining full-band signal, including low-band reconstruction error. Crucially, the quantized low-band feature is fused with the quantized residual feature after RVQ, so residual decoding is conditioned on what the low-band branch actually transmits. This post-quantization cross-band communication turns separate branch coding into coordinated residual coding.

The resulting system targets bitrate scaling and reconstruction quality under a constrained convolutional-decoder budget. At 124~kbps, \projectname~achieves a Mel-spectrogram distance of 0.01296, MAE of 0.00333, and SNR of 26.67~dB, improving all reported reconstruction metrics over the reduced-width DAC baseline at the same rate. Its recurrent-free low-band/full-band residual decoder accounts for 650M convolutional MACs/s, including the cross-band projection. The omitted decoder-side operations are the fixed-size inverse STFT, index-based RVQ reconstruction, framing, buffering, and memory traffic. In separate end-to-end engineering tests, the decoder sustained background playback on commercial mobile devices from multiple major vendors. We treat this as qualitative evidence of feasibility on the tested device-runtime configurations rather than a standardized device-level speedup. Relative to AAC and MP3, \projectname~is competitive on several metrics but retains a gap in 8--16~kHz log-spectral distance. In a separate listening test at 24~kbps per channel, it obtains the highest mean score among the tested codecs in both panels; the supplied analysis reports significance depending on the comparator and panel.

In summary, our main contributions are as follows:
\begin{itemize}
    \item We propose a spectrogram codec with a low-band branch and a full-band residual branch that converts additional RVQ capacity into high-bitrate music reconstruction gains under a constrained convolutional-decoder budget.
    \item We introduce post-quantization cross-band communication and compare it with branches without explicit latent-feature exchange and with pre-residual-quantization communication in controlled ablations.
    \item We evaluate bitrate scaling across music, speech, and general audio using reconstruction metrics, expert listening tests, controlled architecture ablations, and a qualitative end-to-end mobile deployment check.
\end{itemize}

\section{Related Work}

\subsection{Neural Audio Codecs and Tokenization}
Waveform-domain tokenizers such as WavTokenizer and BigCodec emphasize short sequences for audio language modeling~\cite{ji2024wavtokenizer,xin2024bigcodec}. SNAC assigns quantizers to multiple temporal resolutions, while FlexiCodec dynamically merges semantically similar frames~\cite{siuzdak2024snac,li2025flexicodec}. Funcodec and SpecTokenizer construct time--frequency representations, and AudioDec emphasizes streamable real-time reconstruction~\cite{du2024funcodec,wan2025spectokenizer,wu2023audiodec}. General-purpose NACs including SoundStream, EnCodec, and DAC demonstrate strong perceptual reconstruction~\cite{zeghidour2021soundstream,defossez2022high,kumar2023high}. These systems primarily target low-rate transmission, short token length, speech, or language-model compatibility rather than efficient high-bitrate music compression.

Music-oriented codecs and autoencoders have also advanced rapidly. MuCodec targets ultra-low-bitrate music reconstruction by combining acoustic and semantic features~\cite{xu2025mucodecultralowbitratemusic}, HeartCodec provides a high-fidelity tokenizer for music generation~\cite{yang2026heartmulafamilyopensourced}, and the Live Music Models project highlights codec representations for real-time generation~\cite{lyriateam2025livemusicmodels}. $\epsilon$ar-VAE improves music reconstruction through K-weighted and phase-aware objectives~\cite{wang2025earperceptuallydrivenhigh}, while Stable Audio Open demonstrates latent autoencoding for 44.1~kHz generation~\cite{10888461}. Most directly, TQCodec targets 44.1~kHz music streaming from 32 to 128~kbps using a lightweight time-domain backbone, residual SimVQ, phase-aware waveform loss, and perception-driven subband allocation~\cite{he2026tqcodec}. In contrast, our codec operates on the complex spectrogram, models a full-band residual after low-band reconstruction, and communicates between the branch representations after quantization.

\subsection{Frequency-Band Design and Downstream Applications}
Traditional codecs exploit explicit transform-domain frequency structure, including MP3, AAC, and the hybrid design in Opus~\cite{brandenburg1999mp3,valin2016high}. APCodec encodes amplitude and phase spectra in parallel, and APCodec+ adds staged spectral training~\cite{ai2024apcodec,du2024apcodecplus}. SpectroStream also uses a time--frequency representation for general audio~\cite{li2025spectrostream}. Other neural codecs structure frequency information through downsampled branches, independent spectral bands, or frequency-ordered RVQ groups~\cite{ginies2025soft,wang2026bscodec,yang2026harpharmonicawareresidualpartitioning}. In contrast, our efficient high-bitrate codec follows the transform-domain philosophy of traditional music codecs while jointly modeling the complex spectrogram. It uses a low-band branch and a full-band residual branch and fuses their quantized representations after RVQ.

Codec latents are also reused for generation and controllable modeling. LeVo combines music coding with language modeling, while X-Codec injects semantic features before RVQ~\cite{NEURIPS2025_944f0b5d,ye2024codecdoesmatterexploring}. Our focus is high-fidelity, high-bitrate coding rather than generation or manipulation.

\section{Method}
\label{sec:model}

\projectname~combines spectrogram-domain coding, coordinated low-band and full-band residual modeling, and post-quantization cross-band communication.
\begin{figure}[t]
    \centering
    \includegraphics[width=1\linewidth]{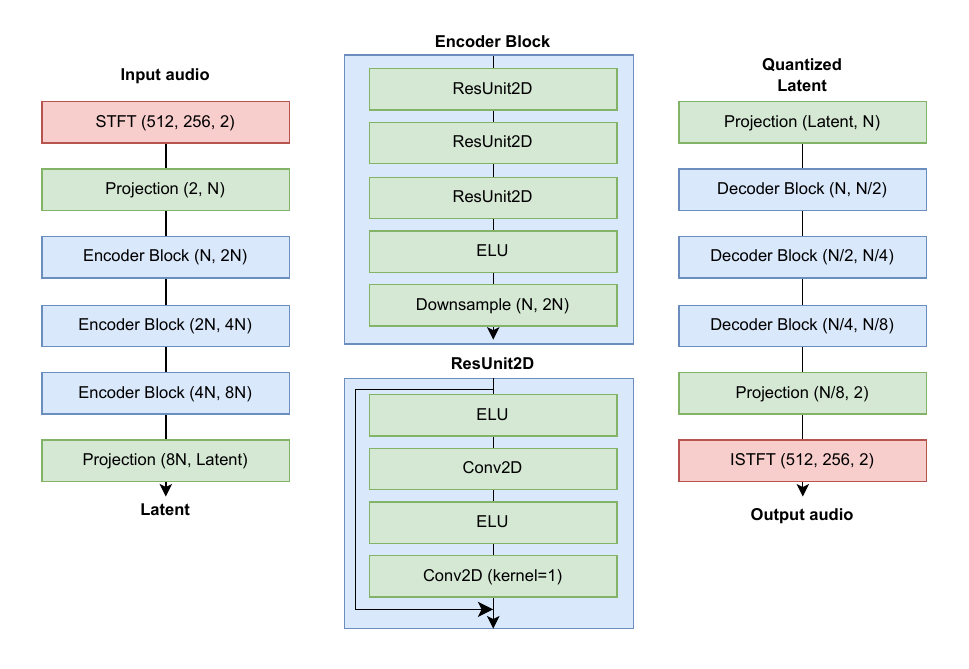}
    \caption{Spectrogram-domain DAC backbone. The waveform is transformed into a complex spectrogram, encoded by a lightweight 2D convolutional encoder, quantized with frame-wise RVQ over merged frequency groups, decoded back to the complex spectrogram domain, and reconstructed with inverse STFT. The hybrid codec reuses this backbone for its low-band branch and full-band residual branch.}
    \label{fig:network}
\end{figure}

\begin{figure}[ht]
    \centering
    \includegraphics[width=\columnwidth]{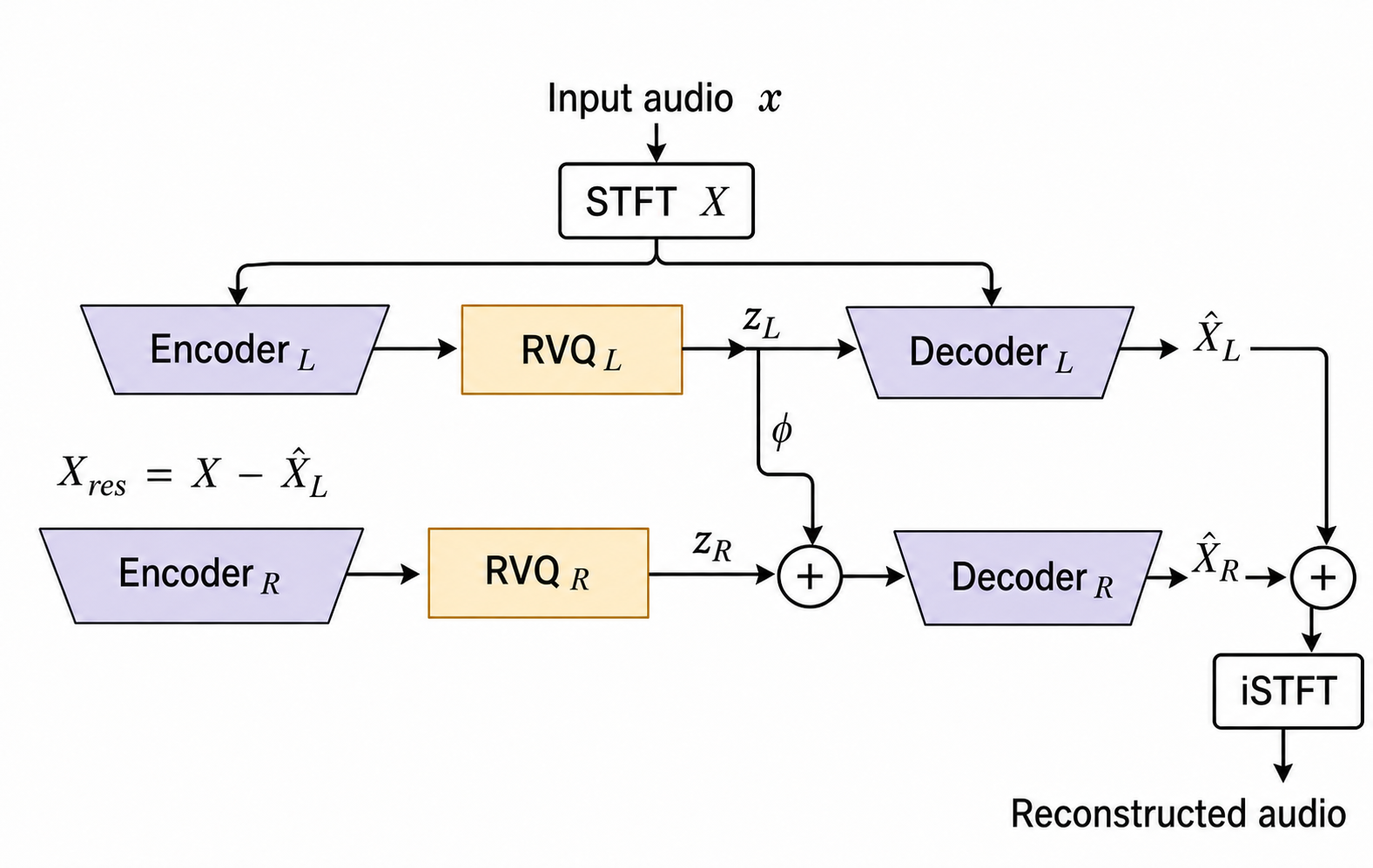}
    \caption{\projectname~with post-quantization cross-band communication and summed band reconstruction.}
    \label{fig:bandbridge_overall}
\end{figure}

\subsection{Spectrogram-Domain DAC Backbone}
Consider DAC \cite{kumar2023high} as a representative neural audio codec. For audio of shape \(B \times C \times T\), its encoder downsamples the waveform, its quantizer discretizes frame-level latents, and its decoder reconstructs the waveform. At high bitrates, this design must learn spectral locality and frequency-dependent allocation implicitly; increasing the frame rate or codebook count also raises computation or bitrate.

The overall hybrid system is shown in Fig.~\ref{fig:bandbridge_overall}. Its two branches reuse the spectrogram-domain DAC backbone detailed in Fig.~\ref{fig:network}. For 44.1 kHz audio, we use a Hann-window STFT with \(n_{\mathrm{fft}}=512\), window length 512, and hop length 256. The real and imaginary components are stacked as channels,
\[
X \in \mathbb{R}^{B \times 2 \times T \times F},
\]
where \(T\) is the number of spectrogram frames and \(F\) is the number of retained frequency bins. We keep the DC bin and remove only the Nyquist bin, so \(F=256\), which is divisible by the frequency downsampling factor used by the encoder. Before the transform, each waveform is right-padded to a multiple of the hop length and the reconstructed waveform is cropped back to the original length. This avoids frame-boundary ambiguity when comparing neural and traditional codecs.

The backbone replaces waveform-domain 1D convolutions with compact 2D spectrogram convolutions and downsamples only along frequency. Three encoder blocks with strides \([1,2]\), \([1,4]\), and \([1,4]\) reduce \(F=256\) to \(F'=8\) groups without temporal downsampling; the mirrored decoder restores the complex spectrogram for inverse STFT. Residual units provide limited temporal context, making the model chunk-streamable without a separate look-ahead buffer, although not sample-level causal. The architecture study uses width 84 for the full-band model and 64 per hybrid branch, matching convolutional decoder MACs and total RVQ capacity but not encoder cost, parameter count, or end-to-end computation. The latent width is 128 and the nonlinearity is HardSwish.

\subsection{Hybrid Low-Band and Full-Band Residual Modeling}

The spectrogram-DAC backbone remains full-band: all frequencies compete for one latent and quantizer stack. We instead allocate capacity explicitly between two branches.

To make bitrate allocation explicit, we instantiate the backbone twice, once for a low-band branch and once for a full-band residual branch. Let \(M_{\mathrm{low}}\) be a binary mask that keeps the lowest half of the frequency bins. The low-band input is
\[
X_{\mathrm{low}} = M_{\mathrm{low}} \odot X.
\]
The low-band branch reconstructs \(\hat{X}_{\mathrm{low}}\), which is padded with zeros outside the selected low-frequency region. The full-band residual branch is then trained on the remaining signal,
\[
X_{\mathrm{res}} = X - \operatorname{sg}(\hat{X}_{\mathrm{low}}),
\qquad
\hat{X}=\hat{X}_{\mathrm{low}}+\hat{X}_{\mathrm{res}}.
\]
Here \(\operatorname{sg}\) stops gradients through the low-band reconstruction without changing its value. Unlike a fixed low/high split, the full-band residual branch corrects both high-frequency detail and low-band errors after the low-band branch has used its bit budget. The low-band cutoff is 0.5 of the retained range (128 of 256 STFT bins); the branch channel-width ratio is \(1{:}1\), and the low-band/full-band-residual codebook-count ratio is \(1{:}2\). Under fixed-length index coding, the latter also determines the branch bitrate ratio.

\subsection{Cross-Band Communication}
Residual reconstruction depends on the transmitted low-band representation, not the clean target. Without explicit latent-feature exchange, low-band quantization errors enter the residual target, but the residual latent cannot adapt directly to the quantized low-band latent. We therefore communicate the quantized low-band feature.

Let \(h_{\mathrm{low}} = E_{\mathrm{low}}(X_{\mathrm{low}})\) and \(h_{\mathrm{res}} = E_{\mathrm{res}}(X_{\mathrm{res}})\) denote the branch latents. The two RVQ stacks first produce
\[
z_{\mathrm{low}} = Q_{\mathrm{low}}(h_{\mathrm{low}}),
\qquad
z_{\mathrm{res}} = Q_{\mathrm{res}}(h_{\mathrm{res}}).
\]
Our post-quantization design aligns the low-band feature using a lightweight projection \(\phi(\cdot)\) and fuses it with the quantized residual feature,
\[
\tilde{z}_{\mathrm{res}} = z_{\mathrm{res}} + \phi(z_{\mathrm{low}}).
\]
The residual decoder consumes \(\tilde{z}_{\mathrm{res}}\), while the low-band decoder consumes \(z_{\mathrm{low}}\); their spectrogram outputs are summed to form \(\hat{X}\). Because both code streams are already transmitted, this communication adds no bitrate. The lightweight projection and addition are included in the decoder computation.

We also evaluate a pre-residual-quantization alternative that injects the quantized low-band feature before residual RVQ,
\[
\tilde{h}_{\mathrm{res}} = h_{\mathrm{res}} + \phi(z_{\mathrm{low}}),
\qquad
z^{\mathrm{pre}}_{\mathrm{res}} = Q_{\mathrm{res}}(\tilde{h}_{\mathrm{res}}).
\]
The ablation shows that communication after residual quantization performs better overall.
The branch latents have shape \(B \times C_{\mathrm{lat}} \times T \times F'\). We merge channel and frequency within each time step,
\[
B \times C_{\mathrm{lat}} \times T \times F'
\rightarrow
B \times T \times (C_{\mathrm{lat}}F').
\]
and apply frame-wise DAC-style factorized RVQ with L2 normalization \cite{van2017neural,yu2021vector}. Without entropy coding or container overhead, each 1024-entry codebook contributes 10 fixed-length bits per frame. Separate codebooks permit adjustable branch allocation. Decoding selects code vectors by index and therefore requires no encoder-style nearest-neighbor search, even with 72 stages.

\subsection{High-Bitrate Training}
\noindent\textbf{Practical RVQ scheduling.}
Deep RVQ stacks can be dominated by early codebooks while later stages remain under-used. Our two-stage curriculum \cite{bengio2009curriculum} progressively activates codebooks during ramp-up, then reduces early-stage quantizer-loss weights during ramp-down to emphasize later residual refinements.

\noindent\textbf{Teacher-student distillation.}
We initialize a lower-rate student from the frozen teacher and reduce its active RVQ depth \cite{hinton2015distilling}. For each branch \(b\in\{\mathrm{low},\mathrm{res}\}\), let
\[
z_b = \sum_{k=1}^{N_b} q_{b,k}
\]
be the summed output of its active stages. We align teacher and student features separately using
\[
\mathcal{L}_{\mathrm{dist}}
= \frac{1}{2}\sum_{b\in\{\mathrm{low},\mathrm{res}\}}
  \frac{1}{D_b}
  \left\|\operatorname{sg}\!\left(z_b^{(t)}\right)-z_b^{(s)}\right\|_2^2.
\]
The student adds \(10\mathcal{L}_{\mathrm{dist}}\) to its other losses; \(\operatorname{sg}\) keeps the teacher frozen. Distillation is compatible with either Mel- or STFT-based reconstruction supervision.

\noindent\textbf{Reconstruction objective.}
The reconstruction objective substantially affects performance. In our ablation, multi-scale Mel loss provides a perceptual constraint but produces higher 8--16~kHz LSD than STFT-based supervision. We therefore replace the Mel term with multi-scale STFT \cite{yamamoto2020parallel} and waveform L1 while retaining adversarial, feature-matching, and VQ objectives:
\[
\mathcal{L}
= \lambda_{\mathrm{stft}}\mathcal{L}_{\mathrm{stft}}
+ \lambda_{1}\mathcal{L}_{1}
+ \lambda_{\mathrm{adv}}\mathcal{L}_{\mathrm{adv}}
+ \lambda_{\mathrm{feat}}\mathcal{L}_{\mathrm{feat}}
+ \lambda_{\mathrm{vq}}\mathcal{L}_{\mathrm{vq}},
\]
where the adversarial and feature-matching terms follow the DAC training setup, and \(\mathcal{L}_{\mathrm{vq}}\) includes commitment and codebook losses. The exact weighting coefficients are provided in the experimental training recipe.

\section{Experiments}
\label{sec:exp}

\begin{table*}[ht]
\centering 
\small

\begin{tabular}{lcccccc}
\toprule
\textbf{Codec} & \textbf{Bitrate} & \textbf{MAE$\downarrow$} & \textbf{LSD$\downarrow$} & \textbf{Mel$\downarrow$} & \textbf{SNR$\uparrow$} & \textbf{Conv. dec. MACs/s$\downarrow$}\\
\midrule
AAC & 124 & \textbf{0.00298} & \underline{0.45381} & 0.09319 & \textbf{27.37722} & - \\
MP3 & 128 & 0.00483 & \textbf{0.38071} & 0.12199 & 24.50856 & - \\
DAC & 124 & 0.00367 & 0.62346 & \underline{0.03613} & 25.31495 & 230G \\
DAC-S & 124 & 0.00517 & 0.74757 & 0.04976 & 21.89747 & \underline{1.7G} \\
\projectname & 124 & \underline{0.00333} & 0.49734 & \textbf{0.01296} & \underline{26.66786} & \textbf{650M} \\
\midrule
AAC & 68 & 0.00880 & \textbf{0.75043} & 0.60639 & 18.25108 & - \\
MP3 & 64 & 0.00886 & 1.19534 & 0.67581 & 18.95967 & - \\
DAC & 68 & \textbf{0.00603} & \underline{0.76175} & \underline{0.07709} & \textbf{21.44532} & 230G \\
DAC-S & 68 & 0.00723 & 0.82353 & 0.09728 & 19.45038 & \underline{1.7G} \\
\projectname & 68 & \underline{0.00690} & 0.77183 & \textbf{0.05315} & \underline{20.17794} & \textbf{650M} \\
\midrule
AAC & 40 & 0.01834 & 2.76694 & 1.79710 & 12.17703 & - \\
MP3 & 40 & 0.01343 & 4.86132 & 4.51554 & 15.16822 & - \\
DAC & 40 & \textbf{0.00983} & \underline{0.83752} & \underline{0.17439} & \textbf{17.47686} & 230G \\
DAC-S & 40 & \underline{0.01105} & 0.85476 & 0.21342 & \underline{16.26354} & \underline{1.7G}\\
\projectname & 40 & 0.01162 & \textbf{0.82807} & \textbf{0.13847} & 15.89560 & \textbf{650M} \\
\midrule
AAC & 26 & 0.02337 & 4.90381 & 5.26376 & 10.41202 & - \\
DAC & 26 & \textbf{0.01387} & \underline{0.85655} & \underline{0.30699} & \textbf{14.77617} & 230G\\
DAC-S & 26 & \underline{0.01514} & 0.86797 & 0.36418 & \underline{13.90445} & \underline{1.7G} \\
\projectname & 26 & 0.01661 & \textbf{0.84235} & \textbf{0.25458} & 13.15799 & \textbf{650M} \\
\midrule
AAC & 12 & 0.03789 & 4.92018 & 14.52675 & 6.30985 & - \\
DAC & 12 & \textbf{0.02485} & 0.89423 & \underline{0.65929} & \textbf{10.22396} & 230G \\
DAC-S & 12 & \underline{0.02658} & \underline{0.89011} & 0.82185 & \underline{9.62037} & \underline{1.7G} \\
\projectname & 12 & 0.02753 & \textbf{0.85425} & \textbf{0.57944} & 9.15063 & \textbf{650M} \\
\bottomrule
\end{tabular}
\normalsize
\caption{Architecture-focused mono bitrate sweep grouped by target rate; MP3 uses the closest standard rate in the 124/68-kbps blocks. \projectname~uses recurrent-free width 64, and the final column includes its cross-band projection. Decoder MACs and RVQ capacity are matched only in the full-band/two-branch comparison. Rates are in kbps; LSD covers 8--16~kHz. Bold/underline mark block-wise best/second-best; MAC ranks exclude unreported values.}
\label{tab:main}
\end{table*}

\begin{table}[ht]
\centering 
\small
\begin{tabular}{lccccc}
\toprule
\textbf{Codec} & \textbf{Dataset} & \textbf{MAE$\downarrow$} & \textbf{LSD$\downarrow$} & \textbf{Mel$\downarrow$} & \textbf{SNR$\uparrow$} \\
\midrule
DAC & VCTK & 0.0014 & 0.783 & 0.024 & 24.43\\
DAC-S & VCTK & 0.0017 & 0.81 & 0.025 & 21.51\\
\projectname & VCTK & \textbf{0.001} & \textbf{0.57} & \textbf{0.006} & \textbf{27.16} \\
\midrule
DAC & FSD50K & 0.0039 & 0.654 & 0.06 & 23.51\\
DAC-S & FSD50K & 0.0058 & 0.725 & 0.083 & 20.30\\
\projectname & FSD50K &  \textbf{0.0022} & \textbf{0.595} & \textbf{0.020} & \textbf{25.70}\\
\bottomrule
\end{tabular}
\normalsize
\caption{Evaluation on mono speech and general audio at 124~kbps.}
\label{tab:others}
\end{table}

\begin{figure}[t]
    \centering
    \includegraphics[width=\columnwidth]{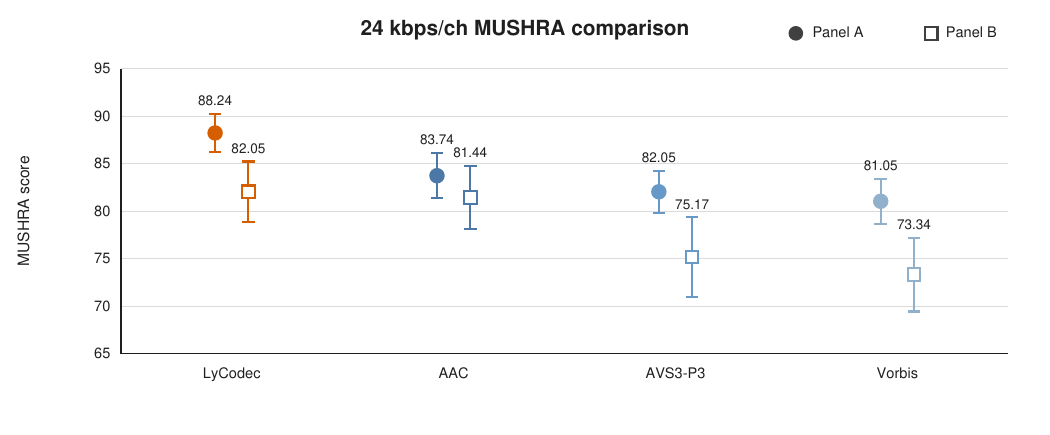}
    \caption{MUSHRA results at 24~kbps/ch from 26 recruited expert listeners, reported separately for two 13-listener panels with 95\% confidence intervals. \projectname~has the highest mean score among the four codecs in both panels. According to the supplied CI95 analysis, its advantage is significant against all three baselines in Panel~A and against AVS3-P3 and Vorbis in Panel~B; the small advantage over AAC in Panel~B is not significant. The supplementary material describes the scope and limitations of these significance statements.}
    \label{fig:subjective}
\end{figure}

\subsection{Training Recipe}
We train the codec on Jamendo \cite{bogdanov2019mtg} and a private music dataset, assigning equal sampling weight to the two sources. MusDBHQ \cite{rafii2019musdb18} contributes no training examples: its official training partition is used only for validation, and its official test split is used only for the reported music evaluation. Unless otherwise noted, we follow DAC for the optimization settings, but use a reconstruction objective that combines multi-scale STFT loss with waveform L1 loss, weighted by 2.0 and 50.0, respectively. Each model is trained for 1M iterations with batch size 16 on 8 NVIDIA H20 GPUs, using one-second audio segments. All neural baselines are trained with the same Jamendo/private-data mixture and the same balanced source-sampling policy. Unless noted otherwise, the low-band cutoff is 0.5 of the retained frequency range, the branch channel-width ratio is \(1{:}1\), and the codebook-count ratio is \(1{:}2\) for the low-band and full-band residual branches, respectively.

We use AdamW with learning rate \(10^{-4}\) and betas \((0.8,0.99)\). The high-bitrate runs use either exponential decay with factor 0.999996 or a cosine schedule, depending on the ablation. The adversarial setup follows the DAC discriminator family: multi-period discriminators with periods \(\{2,3,5,7,11\}\), multi-resolution STFT discriminators with FFT sizes \(\{2048,1024,512\}\), and five frequency bands \([0,0.1]\), \([0.1,0.25]\), \([0.25,0.5]\), \([0.5,0.75]\), and \([0.75,1.0]\). We weight feature matching, adversarial generator, commitment, and codebook losses by 0.2, 0.1, 0.25, and 1.0, respectively. For two-stage variants, the first stage uses the Mel-oriented objective and the second stage switches to STFT plus waveform supervision after 200k iterations.

Training uses identity preprocessing and stochastic augmentation by random phase shifting; waveform rescaling is applied as postprocessing. Validation uses 5-second excerpts and testing uses 10-second excerpts. We save samples every 100k iterations and validate every 1k iterations.

For bitrate-scalable training, we first train the highest-bitrate teacher with the two-stage codebook-activation and quantizer-weighting curriculum described in the method section. Each student is initialized from this frozen teacher, uses fewer active codebooks, and otherwise keeps the same settings. We apply branch-wise feature-level L2 distillation to the summed RVQ outputs without merging the low-band and full-band residual branches, and weight this loss by 10.

\subsection{Bitrate Configuration}
Target rates vary the active codebook count. At 44.1~kHz with hop 256, the codec produces about 172 frames/s. Under fixed-length index coding without entropy coding or container overhead, each 1024-entry codebook contributes 10 bits per frame, giving a payload rate of \(1720N\) bits/s. The 124~kbps configuration uses 72 codebooks split 24/48 between the low-band and full-band residual branches. Reported rates are fixed-length single-channel payloads; traditional baselines are also single-channel. The stereo listening test applies the same single-channel model independently to the left and right channels and reports per-channel rates.

\subsection{Evaluation Metrics and Baselines}
\noindent\textbf{Metrics.} We report upper-frequency LSD (8--16~kHz), SNR, normalized 128-bin Mel-spectrogram distance (Mel), and waveform MAE after trimming signals to their common length. LSD uses a 2048-point Hann STFT with hop 512 and root mean squared log-power error; Mel uses the same FFT and hop. The 8--16~kHz LSD measures upper-frequency spectral error, complementing the Mel-domain metric.

\noindent\textbf{Baselines and decoder accounting.} We compare DAC~\cite{kumar2023high}, a reduced-width DAC-S, AAC, and MP3~\cite{brandenburg1999mp3}. Neural models share the training recipe; traditional codecs use FFmpeg at 44.1~kHz. DAC-family models are controlled reconstruction references rather than end-to-end efficiency-matched competitors. The architecture diagnostic counts convolutional decoder operations, including \projectname's cross-band projection. The proposed low-band/full-band residual model contains no TFCM, LSTM, or GRU. Its omitted playback operations are a fixed 512-point inverse STFT at about 172 frames/s, index-based reconstruction and accumulation for the active RVQ stages, framing and buffering, memory traffic, and platform overhead. These components are not absent from execution; they are excluded because convolutional MACs do not represent their storage and platform costs. In separate end-to-end engineering tests, the 124~kbps decoder sustained background playback on commercial mobile devices from multiple major vendors. Because device models, runtimes, and measurement protocols were not standardized for this study, we use this result only as evidence of feasibility on the tested device-runtime configurations and do not report a wall-clock speedup. Active codebook count changes bitrate but not the convolution-only diagnostic.

\subsection{Objective Evaluation}
Tab.~\ref{tab:main} evaluates the width-64 architecture across rates with fixed neural training data and recipe. Full-band and two-branch \projectname~models match convolutional decoder MACs and RVQ capacity, but not encoder cost or parameters. Subsequent controlled studies increase encoder width to 256 and isolate training and architectural choices.

At 124 kbps, \projectname~achieves the best Mel-spectrogram distance (0.01296), second-best MAE (0.00333), and second-best SNR (26.67). Its recurrent-free low-band/full-band residual decoder uses 650M convolutional MACs/s, compared with 230G for full DAC under the same architecture diagnostic. This comparison supports the efficiency of the proposed neural decoder structure; the mobile check demonstrates feasibility on the tested device-runtime configurations, while neither establishes a hardware-independent latency ratio. \projectname's LSD is higher than AAC and MP3 but lower than both DAC variants.

AAC and MP3 obtain lower 8--16~kHz LSD, while AAC also obtains lower MAE and higher SNR at the highest tested rate. Nevertheless, the proposed codec narrows the reconstruction-quality gap to mature traditional codecs on the reported metrics. Against DAC-S at 124 kbps, \projectname~improves SNR from 21.90 to 26.67 and has a lower convolutional decoder count under the stated convention. We do not compare computational efficiency with AAC or MP3 because their system cost is not measured here.

The remaining upper-frequency LSD gap to AAC and MP3, phase-sensitive waveform MAE, and weaker low-bitrate results identify upper-frequency fidelity and broad bitrate adaptation as the main limitations.

We further evaluate the codec on speech (VCTK \cite{yamagishi2019cstr}) and general audio (FSD50K \cite{fonseca2021fsd50k}) in Tab. \ref{tab:others}. The same trend holds: \projectname~consistently outperforms the neural baselines, indicating that the observed reconstruction gains extend to the evaluated speech and general-audio datasets.

\subsection{Subjective Evaluation}
We recruit 26 expert listeners and conduct the evaluation as two separately analyzed 13-listener panels. Both panels evaluate the same excerpts under the same codec conditions. \projectname~is a single-channel model; for stereo evaluation, it is applied independently to the left and right channels, and all reported rates are per channel. The protocol, codec conditions, aggregate results, and limitations of the supplied significance analysis are provided in the supplementary material.

Fig.~\ref{fig:subjective} focuses on the most informative same-rate comparison. At 24~kbps/ch, \projectname~obtains the highest mean score among AAC, AVS3-P3, and Vorbis in both Panel~A (88.24 versus 83.74, 82.05, and 81.05) and Panel~B (82.05 versus 81.44, 75.17, and 73.34). According to the supplied CI95 analysis, the improvement is significant against all three traditional codecs in Panel~A and against AVS3-P3 and Vorbis in Panel~B; the difference from AAC in Panel~B is not significant. The supplementary material consolidates the remaining same-rate and cross-rate aggregate results in one table and explains why no additional significance is inferred.

\subsection{Ablation Studies and Comparative Analysis}
After the width-64 sweep, controlled ablations use encoder width 256 to study hybrid branches, losses, distillation, and implementation refinements. This raises encoder capacity but leaves the decoder and reported decoder MACs unchanged, so comparisons are meaningful within each table rather than against Tab.~\ref{tab:main}. Lower is better except for SNR.

\subsubsection{Teacher-Student Distillation}
We next study whether a higher-bitrate teacher can guide a lower-bitrate operating point. Tab. \ref{tab:distill_ablation} compares a 124~kbps baseline with two students initialized from a frozen 144~kbps teacher. The L2 loss, weighted by 10, aligns the summed RVQ output of each branch separately; it does not merge the two branches. Feature distillation improves waveform MAE, raises SNR from 28.70 to 29.85, and reduces LSD from 0.539 to 0.421. The ``Distill + STFT loss'' variant retains the same feature-distillation objective but replaces the Mel-based reconstruction loss with the STFT/L1 objective. This further reduces LSD to 0.293 while increasing Mel-spectrogram distance, illustrating the reconstruction-loss trade-off rather than a different form of distillation.

\begin{table}[ht]
\centering
\small
\setlength{\tabcolsep}{12pt}
\resizebox{\columnwidth}{!}{%
\begin{tabular}{lcccc}
\toprule
\textbf{Variant} & \textbf{LSD} & \textbf{SNR} & \textbf{Mel} & \textbf{MAE} \\
\midrule
Baseline & 0.539 & 28.70 & \textbf{0.0140} & 0.0069 \\
Distill & 0.421 & \textbf{29.85} & 0.0210 & \textbf{0.0059} \\
Distill + STFT loss & \textbf{0.293} & 28.75 & 0.0550 & 0.0066 \\
\bottomrule
\end{tabular}
}
\normalsize
\caption{Feature-level distillation ablation on mono audio at 124~kbps. The teacher operates at 144~kbps.}
\label{tab:distill_ablation}
\end{table}

\subsubsection{Hybrid Branch Configuration and Allocation}
We compare a full-band baseline, a low-band-only variant, a full-band residual-branch variant, and cross-band communication variants. This ablation separates the effects of branch capacity, explicit frequency structure, and conditioning on the quantized low-band representation. The low-band-only model cannot reconstruct upper-frequency residual detail.

Tab. \ref{tab:hybrid_allocation_ablation} shows that dropping the full-band residual branch substantially increases Mel-spectrogram distance and marginally degrades LSD (0.539$\rightarrow$0.549). A full-band residual branch without explicit latent-feature exchange improves SNR from 28.70 to 29.85 and reduces Mel-spectrogram distance from 0.014 to 0.010, although LSD increases to 0.560. Post-quantization communication performs best on all four reported metrics (0.529 LSD, 30.98 SNR, 0.0078 Mel, and 0.0056 MAE). Communication before residual quantization is slightly worse on every metric, supporting fusion after both representations are quantized.

\begin{table}[ht]
\centering
\small
\setlength{\tabcolsep}{8pt}
\resizebox{\columnwidth}{!}{%
\begin{tabular}{lcccc}
\toprule
\textbf{Variant} & \textbf{LSD} & \textbf{SNR} & \textbf{Mel} & \textbf{MAE} \\
\midrule
Full-band baseline & 0.539 & 28.70 & 0.0140 & 0.0069 \\
Drop full-band residual & 0.549 & 27.88 & 0.6230 & 0.0074 \\
Full-band residual & 0.560 & 29.85 & 0.0100 & 0.0062 \\
Post-quant. comm. & \textbf{0.529} & \textbf{30.98} & \textbf{0.0078} & \textbf{0.0056} \\
Pre-residual-quant. comm. & 0.540 & 30.40 & 0.0080 & 0.0059 \\
\bottomrule
\end{tabular}
}
\normalsize
\caption{Hybrid branch and cross-band communication ablation on mono audio at 124~kbps. MAE denotes waveform mean absolute error.}
\label{tab:hybrid_allocation_ablation}
\end{table}

\subsubsection{Loss Function Selection}
Tab. \ref{tab:loss_ablation} compares the full-band multi-scale Mel baseline with a Mel variant using \(f_{\max}=16\)~kHz and a multi-scale STFT + waveform-L1 variant. The reconstruction objective substantially affects the error distribution: STFT + L1 achieves the best LSD (0.373) and SNR (28.93) but increases Mel-spectrogram distance (0.064 vs.\ 0.014). Thus, stronger STFT supervision reduces 8--16~kHz spectral error while shifting the trade-off toward the Mel-domain metric. We use STFT/L1 when prioritizing LSD-sensitive reconstruction and retain the Mel variants as references.

\begin{table}[ht]
\centering
\small
\setlength{\tabcolsep}{8pt}
\resizebox{\columnwidth}{!}{%
\begin{tabular}{lcccc}
\toprule
\textbf{Variant} & \textbf{LSD} & \textbf{SNR} & \textbf{Mel} & \textbf{MAE} \\
\midrule
Multi-scale Mel & 0.539 & 28.70 & \textbf{0.0140} & 0.0069 \\
Mel, $f_{\max}=16$\,kHz & 0.522 & 28.00 & 0.0400 & 0.0074 \\
Multi-scale STFT + L1 & \textbf{0.373} & \textbf{28.93} & 0.0640 & \textbf{0.0058} \\
\bottomrule
\end{tabular}
}
\normalsize
\caption{Loss ablation on mono audio at 124~kbps.}
\label{tab:loss_ablation}
\end{table}

\subsubsection{Implementation Refinements}
Tab. \ref{tab:arch_ablation} reports quality-only exploratory refinements. Lite reduces each residual block from three convolutions to two; cutoff denotes 16~kHz. None is part of the proposed 650M-MAC decoder. The variants provide no consistent improvement: the cutoff variant obtains the best 8--16~kHz LSD but substantially increases Mel-spectrogram distance, while recurrent variants trade LSD against the other metrics. We therefore retain the recurrent-free low-band/full-band residual decoder.

\begin{table}[ht]
\centering
\small
\setlength{\tabcolsep}{1.6pt}
\resizebox{\columnwidth}{!}{%
\begin{tabular}{lcccc}
\toprule
\textbf{Variant} & \textbf{LSD} & \textbf{SNR} & \textbf{Mel} & \textbf{MAE} \\
\midrule
STFT-loss baseline & 0.242 & 31.05 & 0.0510 & 0.0050 \\
Cross-band + width 64 + TFCM & 0.290 & 33.18 & 0.0520 & 0.0040 \\
Cross-band + width 64 + TFCM + scheduler & 0.275 & \textbf{33.48} & 0.0420 & \textbf{0.0039} \\
Cross-band + width 64 + TFCM + scheduler + Lite + cutoff & \textbf{0.230} & 32.04 & 0.6400 & 0.0045 \\
\midrule
Full-band residual + intra-LSTM + two-stage & 0.249 & 32.07 & 0.0147 & 0.0046 \\
Full-band residual + intra-GRU + two-stage & 0.283 & 33.34 & 0.0078 & 0.0040 \\
\bottomrule
\end{tabular}
}
\normalsize
\caption{Quality-only implementation ablation at 144~kbps. Lite uses two rather than three convolutions per residual block; cutoff denotes 16~kHz.}
\label{tab:arch_ablation}
\end{table}

\section{Discussion}
\label{sec:discussion}

\noindent\textbf{Limitations.}
While \projectname~achieves strong high-bitrate results, several limitations remain. Its higher 8--16~kHz LSD indicates an upper-frequency spectral-reconstruction gap relative to AAC and MP3. The remaining waveform-level error suggests room for improvement through phase-aware objectives, and the model is less competitive at and below 26~kbps on waveform-domain metrics, reflecting its specialization for high-bitrate operation. All objective experiments use single-channel audio. For the expert listening study, the same single-channel model is applied independently to the left and right channels, and rates are reported per channel. The implementation supports chunked streaming without a separate look-ahead buffer but is not strictly causal at the sample level. End-to-end tests across multiple commercial mobile devices sustained background playback, capturing transforms, RVQ reconstruction, buffering, and memory traffic in execution and demonstrating feasibility on the tested device-runtime configurations. However, these engineering tests were not a standardized benchmark: we do not report cross-device latency, energy, peak memory, or a hardware-level speedup over the baselines. Strict causality, standardized resource measurements, and inter-channel redundancy remain deployment directions.

\section{Conclusion}
We presented \projectname, a spectrogram-domain codec that coordinates a low-band branch and a full-band residual branch after RVQ. At 124~kbps, it improves reconstruction over a reduced-width DAC baseline under the reported convolutional-decoder accounting convention. Results across music, speech, and general audio support the design, while upper-frequency fidelity and standardized cross-device latency benchmarking remain open challenges.

\clearpage
\bibliography{mybib}

@article{zeghidour2021soundstream,
  title={Soundstream: An end-to-end neural audio codec},
  author={Zeghidour, Neil and Luebs, Alejandro and Omran, Ahmed and Skoglund, Jan and Tagliasacchi, Marco},
  journal={IEEE/ACM Transactions on Audio, Speech, and Language Processing},
  volume={30},
  pages={495--507},
  year={2021},
  publisher={IEEE}
}

@article{defossez2022high,
  title={High fidelity neural audio compression},
  author={D{\'e}fossez, Alexandre and Copet, Jade and Synnaeve, Gabriel and Adi, Yossi},
  journal={arXiv preprint arXiv:2210.13438},
  year={2022}
}

@article{kumar2023high,
  title={High-fidelity audio compression with improved rvqgan},
  author={Kumar, Rithesh and Seetharaman, Prem and Luebs, Alejandro and Kumar, Ishaan and Kumar, Kundan},
  journal={Advances in Neural Information Processing Systems},
  volume={36},
  pages={27980--27993},
  year={2023}
}

@inproceedings{du2024funcodec,
  title={Funcodec: A fundamental, reproducible and integrable open-source toolkit for neural speech codec},
  author={Du, Zhihao and Zhang, Shiliang and Hu, Kai and Zheng, Siqi},
  booktitle={ICASSP 2024-2024 IEEE International Conference on Acoustics, Speech and Signal Processing (ICASSP)},
  pages={591--595},
  year={2024},
  organization={IEEE}
}

@article{wan2025spectokenizer,
  title={SpecTokenizer: A lightweight streaming codec in the compressed spectrum domain},
  author={Wan, Zixiang and Zhang, Guochang and He, Yifeng and Wei, Jianqiang},
  journal={arXiv preprint arXiv:2510.21209},
  year={2025}
}

@article{li2025spectrostream,
  title={SpectroStream: A Versatile Neural Codec for General Audio},
  author={Li, Yunpeng and Han, Kehang and McWilliams, Brian and Borsos, Zalan and Tagliasacchi, Marco},
  journal={arXiv preprint arXiv:2508.05207},
  year={2025}
}

@inproceedings{10888461,
  author={Evans, Zach and Parker, Julian D. and Carr, CJ and Zukowski, Zack and Taylor, Josiah and Pons, Jordi},
  booktitle={ICASSP 2025 - 2025 IEEE International Conference on Acoustics, Speech and Signal Processing (ICASSP)},
  title={Stable Audio Open},
  year={2025},
  pages={1--5},
  doi={10.1109/ICASSP49660.2025.10888461}
}

@article{wang2025earperceptuallydrivenhigh,
  title={Back to Ear: Perceptually Driven High Fidelity Music Reconstruction},
  author={Kangdi Wang and Zhiyue Wu and Dinghao Zhou and Rui Lin and Junyu Dai and Tao Jiang},
  journal={arXiv preprint arXiv:2509.14912},
  year={2025},
  eprint={2509.14912},
  archivePrefix={arXiv},
  primaryClass={cs.SD},
  url={https://arxiv.org/abs/2509.14912}
}

@conference {bogdanov2019mtg,
    author = "Bogdanov, Dmitry and Won, Minz and Tovstogan, Philip and Porter, Alastair and Serra, Xavier",
    title = "The MTG-Jamendo Dataset for Automatic Music Tagging",
    booktitle = "Machine Learning for Music Discovery Workshop, International Conference on Machine Learning (ICML 2019)",
    year = "2019",
    address = "Long Beach, CA, United States",
    url = "http://hdl.handle.net/10230/42015"
}

@article{fonseca2021fsd50k,
  title={Fsd50k: an open dataset of human-labeled sound events},
  author={Fonseca, Eduardo and Favory, Xavier and Pons, Jordi and Font, Frederic and Serra, Xavier},
  journal={IEEE/ACM Transactions on Audio, Speech, and Language Processing},
  volume={30},
  pages={829--852},
  year={2021},
  publisher={IEEE}
}

@article{rafii2019musdb18,
  title={MUSDB18-HQ-an uncompressed version of MUSDB18},
  author={Rafii, Zafar and Liutkus, Antoine and St{\"o}ter, Fabian-Robert and Mimilakis, Stylianos Ioannis and Bittner, Rachel},
  journal={(No Title)},
  year={2019},
  publisher={zenodo}
}

@article{ji2024wavtokenizer,
  title={WavTokenizer: An Efficient Acoustic Discrete Codec Tokenizer for Audio Language Modeling},
  author={Ji, Shengpeng and Jiang, Ziyue and Wang, Wen and Chen, Yifu and Fang, Minghui and Zuo, Jialong and Yang, Qian and Cheng, Xize and Wang, Zehan and Li, Ruiqi and Zhang, Ziang and Yang, Xiaoda and Huang, Rongjie and Jiang, Yidi and Chen, Qian and Zheng, Siqi and Wang, Wen and Zhao, Zhou},
  journal={arXiv preprint arXiv:2408.16532},
  year={2024}
}

@article{xin2024bigcodec,
  title={BigCodec: Pushing the Limits of Low-Bitrate Neural Speech Codec},
  author={Xin, Detai and Tan, Xu and Takamichi, Shinnosuke and Saruwatari, Hiroshi},
  journal={arXiv preprint arXiv:2409.05377},
  year={2024}
}

@article{xu2025mucodecultralowbitratemusic,
  title={MuCodec: Ultra Low-Bitrate Music Codec},
  author={Xu, Yaoxun and Chen, Hangting and Yu, Jianwei and Tan, Wei and Gu, Rongzhi and Lei, Shun and Lin, Zhiwei and Wu, Zhiyong},
  journal={arXiv preprint arXiv:2409.13216},
  year={2024}
}

@article{yang2026heartmulafamilyopensourced,
  title={HeartMuLa: A Family of Open Sourced Music Foundation Models},
  author={Yang, Dongchao and Xie, Yuxin and Yin, Yuguo and Wang, Zheyu and Yi, Xiaoyu and Zhu, Gongxi and Weng, Xiaolong and Xiong, Zihan and Ma, Yingzhe and Cong, Dading and Liu, Jingliang and Huang, Zihang and Ru, Jinghan and Huang, Rongjie and Wan, Haoran and Wang, Peixu and Yu, Kuoxi and Wang, Helin and Liang, Liming and Zhuang, Xianwei and Wang, Yuanyuan and Guo, Haohan and Cao, Junjie and Ju, Zeqian and Liu, Songxiang and Cao, Yuewen and Weng, Heming and Zou, Yuexian},
  journal={arXiv preprint arXiv:2601.10547},
  year={2026}
}

@article{lyriateam2025livemusicmodels,
  title={Live Music Models},
  author={{Lyria Team} and Caillon, Antoine and McWilliams, Brian and Tarakajian, Cassie and Simon, Ian and Manco, Ilaria and Engel, Jesse and Constant, Noah and Li, Pen and Denk, Timo I. and Lalama, Alberto and Agostinelli, Andrea and Huang, Anna and Manilow, Ethan and Brower, George and Erdogan, Hakan and Lei, Heidi and Rolnick, Itai and Grishchenko, Ivan and Orsini, Manu and Kastelic, Matej and Zuluaga, Mauricio and Verzetti, Mauro and Dooley, Michael and Skopek, Ondrej and Ferrer, Rafael and Borsos, Zal{\'a}n and van den Oord, {{\"A}aron} and Eck, Douglas and Collins, Eli and Baldridge, Jason and Hume, Tom and Donahue, Chris and Han, Kehang and Roberts, Adam},
  journal={arXiv preprint arXiv:2508.04651},
  year={2025}
}

@article{valin2016high,
  title={High-Quality, Low-Delay Music Coding in the Opus Codec},
  author={Valin, Jean-Marc and Maxwell, Gregory and Terriberry, Timothy B. and Vos, Koen},
  journal={arXiv preprint arXiv:1602.04845},
  year={2016}
}

@article{ginies2025soft,
  title={Soft Disentanglement in Frequency Bands for Neural Audio Codecs},
  author={Ginies, Benoit and Bie, Xiaoyu and Fercoq, Olivier and Richard, Ga{\"e}l},
  journal={arXiv preprint arXiv:2510.03735},
  year={2025}
}

@article{wang2026bscodec,
  title={BSCodec: A Band-Split Neural Codec for High-Quality Universal Audio Reconstruction},
  author={Wang, Haoran and Shi, Jiatong and Tian, Jinchuan and Li, Bohan and Yu, Kai and Watanabe, Shinji},
  journal={arXiv preprint arXiv:2511.06150},
  year={2025}
}

@inproceedings{NEURIPS2025_944f0b5d,
  title={LeVo: High-Quality Song Generation with Multi-Preference Alignment},
  author={Lei, Shun and Xu, Yaoxun and Lin, Zhiwei and Zhang, Huaicheng and Tan, Wei and Chen, Hangting and Yu, Jianwei and Zhang, Yixuan and Yang, Chenyu and Zhu, Haina and Wang, Shuai and Wu, Zhiyong and Yu, Dong},
  booktitle={Advances in Neural Information Processing Systems},
  year={2025}
}

@article{ye2024codecdoesmatterexploring,
  title={Codec Does Matter: Exploring the Semantic Shortcoming of Codec for Audio Language Model},
  author={Ye, Zhen and Sun, Peiwen and Lei, Jiahe and Lin, Hongzhan and Tan, Xu and Dai, Zheqi and Kong, Qiuqiang and Chen, Jianyi and Pan, Jiahao and Liu, Qifeng and Guo, Yike and Xue, Wei},
  journal={arXiv preprint arXiv:2408.17175},
  year={2024}
}

@article{yu2021vector,
  title={Vector-Quantized Image Modeling with Improved VQGAN},
  author={Yu, Jiahui and Li, Xin and Koh, Jing Yu and Zhang, Han and Pang, Ruoming and Qin, James and Ku, Alexander and Xu, Yuanzhong and Baldridge, Jason and Wu, Yonghui},
  journal={arXiv preprint arXiv:2110.04627},
  year={2021}
}

@article{brandenburg1999mp3,
  title={MP3 and AAC Explained},
  author={Brandenburg, Karlheinz},
  journal={Audio Engineering Society Convention 17},
  year={1999}
}

@inproceedings{yamagishi2019cstr,
  title={CSTR VCTK Corpus: English Multi-Speaker Corpus for CSTR Voice Cloning Toolkit},
  author={Yamagishi, Junichi and Veaux, Christophe and MacDonald, Kirsten},
  booktitle={The Centre for Speech Technology Research (CSTR), University of Edinburgh},
  year={2019}
}

@inproceedings{yamamoto2020parallel,
  title = {Parallel {WaveGAN}: A Fast Waveform Generation Model Based on Generative Adversarial Networks with Multi-Resolution Spectrogram},
  author = {Yamamoto, Ryuichi and Song, Eunwoo and Kim, Jae-Min},
  booktitle = {ICASSP 2020-2020 IEEE International Conference on Acoustics, Speech and Signal Processing (ICASSP)},
  year = {2020},
  organization = {IEEE}
}

@inproceedings{van2017neural,
  title = {Neural Discrete Representation Learning},
  author = {van den Oord, Aaron and Vinyals, Oriol and Kavukcuoglu, Koray},
  booktitle = {Advances in Neural Information Processing Systems},
  volume = {30},
  year = {2017}
}

@inproceedings{bengio2009curriculum,
  title = {Curriculum Learning},
  author = {Bengio, Yoshua and Louradour, J{\'e}r{\^o}me and Collobert, Ronan and Weston, Jason},
  booktitle = {Proceedings of the 26th Annual International Conference on Machine Learning (ICML)},
  year = {2009}
}

@article{hinton2015distilling,
  title = {Distilling the Knowledge in a Neural Network},
  author = {Hinton, Geoffrey and Vinyals, Oriol and Dean, Jeff},
  journal = {arXiv preprint arXiv:1503.02531},
  year = {2015}
}

@article{he2026tqcodec,
  title={TQCodec: Towards Neural Audio Codec for High-Fidelity Music Streaming},
  author={He, Lixing and Chen, Zhouxuan and Liu, Mingshuai and Sun, Xinran and Wang, Wucheng and Li, Minfu and Kong, Lingcheng and Zhao, Weifeng and Zhou, Wenjiang},
  journal={arXiv preprint arXiv:2603.01592},
  year={2026}
}

@misc{yang2026harpharmonicawareresidualpartitioning,
      title={HARP: Harmonic-Aware Residual Partitioning for Neural Audio Codecs},
      author={Qiaoyu Yang and Lixing He and Binyue Deng and Weifeng Zhao},
      year={2026},
      eprint={2607.16657},
      archivePrefix={arXiv},
      primaryClass={cs.SD},
      url={https://arxiv.org/abs/2607.16657},
}

@article{li2025flexicodec,
  title={FlexiCodec: A Dynamic Neural Audio Codec for Low Frame Rates},
  author={Li, Jiaqi and Qian, Yao and Hu, Yuxuan and Zhang, Leying and Wang, Xiaofei and Lu, Heng and Thakker, Manthan and Li, Jinyu and Zhao, Sheng and Wu, Zhizheng},
  journal={arXiv preprint arXiv:2510.00981},
  year={2025}
}

@article{ai2024apcodec,
  title={APCodec: A Neural Audio Codec with Parallel Amplitude and Phase Spectrum Encoding and Decoding},
  author={Ai, Yang and Jiang, Xiao-Hang and Lu, Ye-Xin and Du, Hui-Peng and Ling, Zhen-Hua},
  journal={arXiv preprint arXiv:2402.10533},
  year={2024}
}

@article{du2024apcodecplus,
  title={APCodec+: A Spectrum-Coding-Based High-Fidelity and High-Compression-Rate Neural Audio Codec with Staged Training Paradigm},
  author={Du, Hui-Peng and Ai, Yang and Zheng, Rui-Chen and Ling, Zhen-Hua},
  journal={arXiv preprint arXiv:2410.22807},
  year={2024}
}

@article{siuzdak2024snac,
  title={SNAC: Multi-Scale Neural Audio Codec},
  author={Siuzdak, Hubert and Gr{\"o}tschla, Florian and Lanzend{\"o}rfer, Luca A.},
  journal={arXiv preprint arXiv:2410.14411},
  year={2024}
}

@article{wu2023audiodec,
  title={AudioDec: An Open-source Streaming High-fidelity Neural Audio Codec},
  author={Wu, Yi-Chiao and Gebru, Israel D. and Markovi{\'c}, Dejan and Richard, Alexander},
  journal={arXiv preprint arXiv:2305.16608},
  year={2023}
}

\end{document}